# Skyward-routing radiative cooler for urban heat mitigation

Weifeng Meng[1,2†], Fei Xie[1,3†], Tianrui Mu[1,3], Sishu Ai[1,3], Mingda Ge[4,5], Hao Pan[1,3], Jiawei Wang[1,3], Yang An[1,3], Kuilong Song[1,3], Caiyan Qin[6], Fuqiang Wang[2*], Yong Shuai[2], Wei Li[1,3*]

[1]GPL Photonics Laboratory, State Key Laboratory of Luminescence Science and Technology, Changchun Institute of Optics, Fine Mechanics and Physics, Chinese Academy of Sciences; Changchun, 130033, China.

[2]School of Energy Science and Engineering, Harbin Institute of Technology; Harbin, 150001, China.

[3]University of Chinese Academy of Sciences; Beijing, 100049, China.

[4]Changchun Institute of Optics, Fine Mechanics and Physics, Chinese Academy of Sciences; Changchun, 130033, China.

[5]Jilin Provincial Key Laboratory of Intelligent Wavefront Sensing and Control; Changchun, 130033, China.

[6]School of Robotics and Advanced Manufacture, Harbin Institute of Technology; Shenzhen, 518055, China.

*Correspondence to weili1@ciomp.ac.cn; wangfuqiang@hitwh.edu.cn

†These authors contributed equally to this work

# Abstract

**Radiative cooling is a promising passive strategy for dissipating heat into outer space. However, existing radiative coolers face a fundamental challenge in urban heat mitigation. Their specular or diffuse reflection can intensify solar trapping, while omnidirectional thermal emission facilitates longwave radiative exchange with hot canyon surfaces. These effects limit facade cooling, elevate ground temperatures, and increase pedestrian-level radiant heat exposure. Here, we introduce a skyward-routing radiative cooler that addresses this challenge by directing reflected sunlight and thermal emission toward the sky, thereby enhancing facade cooling and improving pedestrian thermal comfort. Compared with conventional diffuse and specular radiative coolers, respectively, our cooler achieves daytime-average reductions of 1.9 and 5.3 °C in facade temperature, 5.5 and 17.5 °C in ground temperature, and 9.7 and 17.7 °C in pedestrian-level mean radiant temperature. A newly developed ray-tracing-coupled urban canopy model further demonstrates that these benefits persist across diverse canyon morphologies and climates. Our work addresses the fundamental challenge in radiative cooling for urban heat mitigation by manipulating radiative energy flows in complex urban environments, opening a new pathway toward climate-resilient and sustainable cities.**

# Main Text

Escalating heat accumulation in densely built urban environments has become a major environmental and public health challenge, with climate models projecting millions of temperature-related deaths in European cities by the end of the century[1–3]. Exacerbated by heat-absorbing urban surfaces and restricted radiative heat loss within densely built urban canyons, the intensifying urban heat island (UHI) effect increases building cooling demand and pedestrian heat exposure, with cooling electricity use increasing by an average of 13.8% per 1 °C of warming[4–6]. Critically, solar radiation and thermal emission from heated urban surfaces can create a radiant thermal environment equivalent to temperatures 10-20 °C above ambient air, substantially increasing physiological heat stress[7]. This dual challenge underscores an urgent need for scalable cooling strategies that alleviate urban heat without increasing energy demand. Over the past decade, radiative cooling has emerged as a promising passive cooling technology that dissipates heat into outer space through the atmospheric transparency window[8–16], offering a sustainable approach to addressing the growing thermal management challenges of buildings and urban environments[17–29].

Existing radiative coolers typically target high solar reflectivity and high thermal emissivity, with predominantly specular (e.g., multilayer films) or diffuse (e.g., nanoparticles, nanofibers, and porous structures) solar reflection and omnidirectional thermal emission[8,11,14,30–32]. However, when deployed on building facades, these characteristics pose a fundamental challenge to simultaneously cooling individual facades and mitigating heat across urban canyons (Fig. 1a). Their strong specular or diffuse reflection can redirect sunlight toward the ground and neighboring facades, intensifying solar trapping and increasing shortwave radiative loading within the canyon, while their omnidirectional thermal emission facilitates longwave radiative exchange with hot canyon surfaces. The downward solar reflection and thermal emission contribute to heat accumulation within urban canyons, limiting facade cooling, elevating ground temperatures, and increasing pedestrian-level mean radiant temperature (MRT), a key indicator of radiant heat exposure. Consequently, merely increasing the solar reflectivity of building facades could improve individual facade cooling, but cannot effectively mitigate heat at the urban-canyon scale (Supplementary Fig. 1). Therefore, the challenge is to simultaneously suppress solar loading and longwave radiative coupling within urban canyons while maintaining effective facade cooling.

Addressing this challenge requires a radiative cooler to satisfy a stringent set of constraints. First, in the solar spectrum, the reflected sunlight must be efficiently redirected toward the sky to minimize solar loading on canyon surfaces (Fig. 1b). Although traditional retroreflective materials (e.g., glass beads and micro-prisms) exhibit inherent retroreflective properties, they generally suffer from insufficient broadband solar retro-reflectivity and lack the geometric tunability required to optimize the reflection distribution[33–35]. More critically, these structures exhibit omnidirectional thermal emission, which enhances radiative heat exchange with surrounding surfaces and limits facade cooling. Therefore, the second constraint requires strong angular selectivity in thermal emission, preferentially directing heat dissipation toward the cold sky while reducing longwave radiative heat exchange within urban canyons. Although recent advances in vertical radiative cooling have achieved angularly asymmetric thermal emission, they typically rely on uncontrolled diffuse or specular solar reflection, inevitably redirecting solar heat onto adjacent structures or pedestrians[17,36].

Here, we propose a skyward-routing radiative cooler (SRRC) that enables coordinated directional control of reflected solar radiation and thermal emission to reshape radiative energy flows within urban canyons. The SRRC features an asymmetric sawtooth structure with its two inclined facets coated with distinct spectrally selective multilayer films. This configuration redirects incident sunlight back to the sky to suppress solar radiation trapping within the urban canyon, while routing longwave thermal emission toward the sky and minimizing longwave radiative exchange with hot surrounding surfaces. Outdoor experiments demonstrate that, compared with conventional diffuse and specular radiative coolers, the SRRC achieves daytime-average reductions of 1.9 and 5.3 °C in facade temperature, 5.5 and 17.5 °C in ground temperature, and 9.7 and 17.7 °C in pedestrian-level MRT. Furthermore, to evaluate the performance of the SRRC at the urban-canyon scale, we develop a ray-tracing-coupled urban canopy model (RT-UCM), which explicitly resolves the complex spectral and directional radiative heat transfer within urban canyons, moving beyond the Lambertian assumptions and simplified view factors of conventional models. We demonstrate the robust urban heat mitigation potential of the SRRC across both diverse urban geometries and a wide range of global climatic conditions. Our work addresses this fundamental challenge in radiative cooling for urban heat mitigation by coordinating radiative energy flows in complex urban environments, providing a passive pathway toward heat-resilient and sustainable urban development.

## Analysis and design of the SRRC

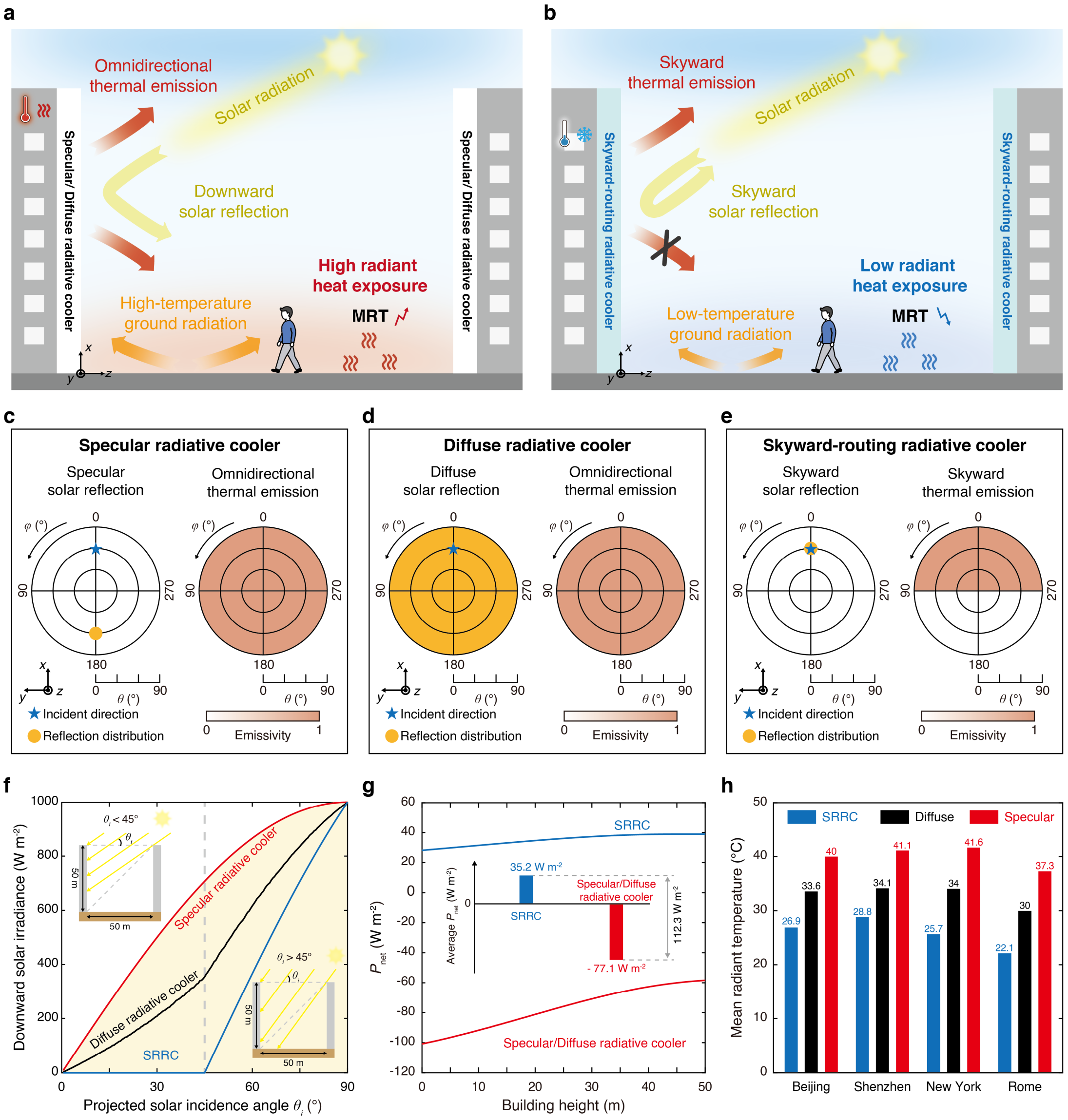

**Fig. 1. Concept of a skyward-routing radiative cooler for urban heat mitigation. a**, Conventional radiative coolers on building facades reflect sunlight downward toward urban canyons and absorb longwave radiation from heated ground surfaces, thereby exacerbating heat accumulation and increasing radiant heat exposure, as reflected by the mean radiant temperature (MRT). **b,** In contrast, the skyward-routing radiative cooler (SRRC) routes both reflected solar radiation and thermal emission skyward to minimize solar absorption within urban canyons as well as the absorption of ground radiation, leading to a lower MRT. **c-e**, Solar reflection distribution and angular emissivity of a conventional specular radiative cooler (c), a diffuse radiative cooler (d) and an ideal SRRC (e). The blue stars denote the incident direction and the orange regions indicate the corresponding angular distributions of reflection. The $\theta$ (zenith) and $\varphi$ (azimuth) angles define the direction of solar reflection and thermal emission. **f**, Downward solar irradiance within the urban canyon as a function of the projected solar incidence angle $\theta_i$ for facades equipped with a conventional specular radiative cooler, a diffuse radiative cooler, and an ideal SRRC. Insets show representative cases with low and high solar incidence angles. **g**, Net cooling power at different locations on a building facade covered with an ideal SRRC or a conventional radiative cooler. All coolers are assumed to have zero absorption in the solar spectrum. The average cooling power of the SRRC is about 112.3 W $m^{-2}$ higher than that of conventional radiative coolers with omnidirectional broadband emission. The ambient, ground, and opposite building facade temperatures are assumed to be 30 °C, 60 °C, and 50 °C, respectively. **h**, Daily-average MRT in urban canyons equipped with a specular radiative cooler, a diffuse radiative cooler, or an ideal SRRC across different cities under clear-sky summer conditions. In (f-h), the canyon consists of two buildings with the same height of 50 m and a spacing of 50 m.

We first theoretically reveal the full potential of an ideal SRRC (Fig. 1e) and compare it with conventional specular (Fig. 1c) and diffuse (Fig. 1d) radiative coolers with omnidirectional broadband thermal emission. All coolers are assumed to have zero solar absorption, so that the comparison focuses only on the angular redistribution of reflected solar radiation and thermal emission. The ideal SRRC substantially reduces the downward solar irradiance within the urban canyon compared with conventional radiative coolers across a broad range of projected solar incidence angles (Fig. 1f, Supplementary Note 1 and Supplementary Fig. 2). The ideal SRRC routes nearly all reflected sunlight toward the sky under low-to-moderate incidence angles, whereas the specular radiative cooler traps all reflected sunlight within the canyon, and the diffuse radiative cooler allows only partial escape toward the sky. The skyward thermal emission of the SRRC also suppresses parasitic longwave radiative heat exchange with surrounding hot surfaces, enhancing the building facade cooling power by about 112.3 W $m^{-2}$ compared with conventional radiative coolers (Fig. 1g). By simultaneously reducing downward solar irradiance and parasitic longwave radiative heat exchange, the SRRC effectively lowers pedestrian-level MRT within urban canyons. To evaluate the performance of the ideal SRRC under different climatic conditions, we further calculate the whole-day average MRT for four representative cities (Fig. 1h). Across all four cities, the SRRC consistently achieves the lowest MRT, demonstrating its potential to reduce pedestrian radiant heat exposure and mitigate urban heat.

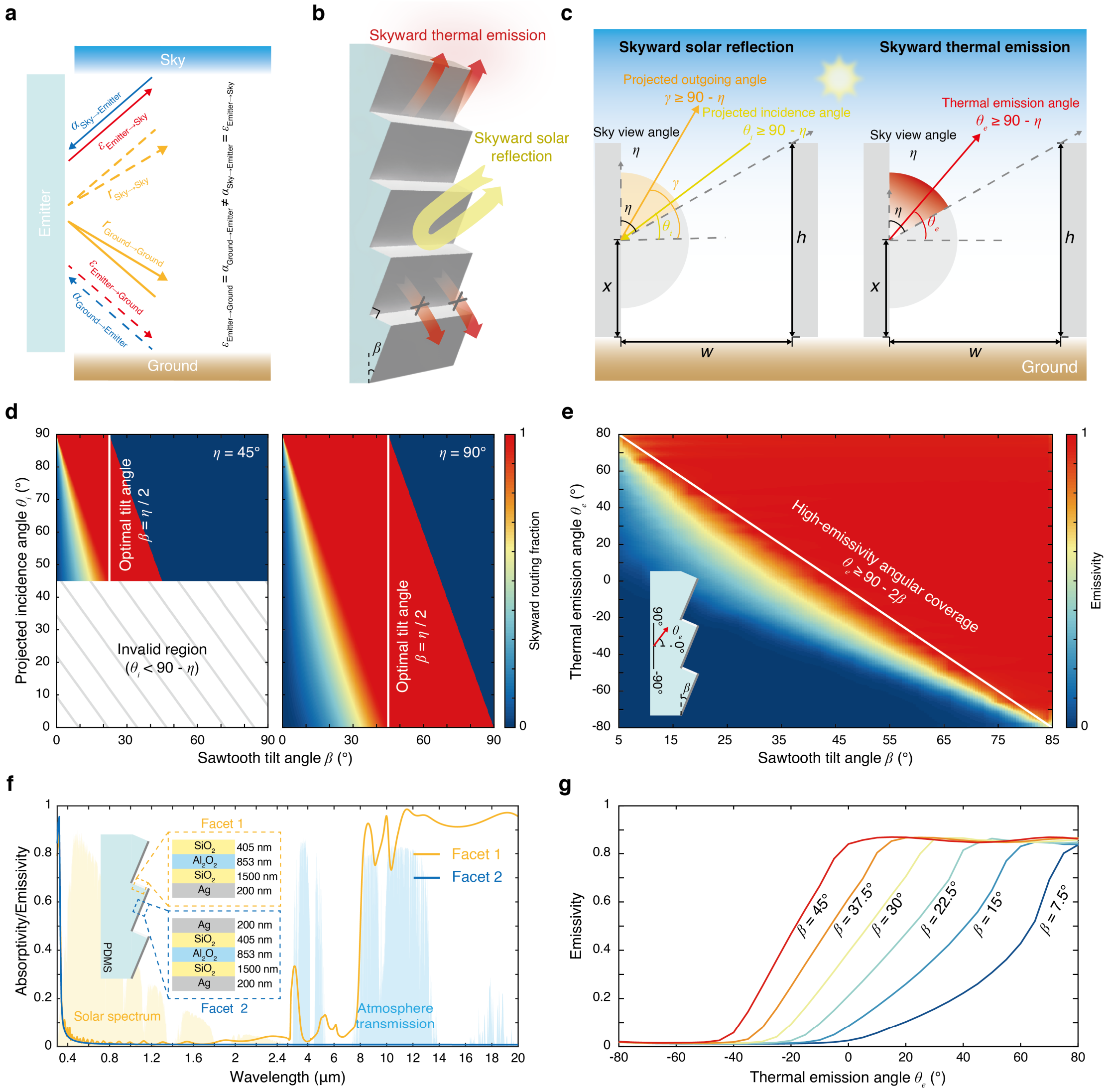

**Fig. 2. Design of the SRRC. a,** Fundamental constraints imposed by reciprocity and thermodynamics. For a reciprocal emitter with multiple radiative channels, angularly asymmetric thermal emission is accompanied by asymmetric reflection when the geometric symmetry is broken. **b,** Schematic of the SRRC consisting of a right-angle sawtooth grating with a tilt angle $\beta$ for simultaneous skyward routing of both reflected solar radiation and thermal emission. **c,** Urban-canyon geometry determines the angular constraints for skyward routing of reflected solar radiation and thermal emission. The local sky view angle $\eta$ determines whether incident sunlight reaches a facade point and whether reflected or emitted radiation can escape to the sky. **d,** Skyward-routing fraction of reflected solar radiation for the SRRC as a function of the projected solar incidence angle $\theta_i$ and sawtooth tilt angle $\beta$ under local sky view angles of $\eta = 45°$ and $\eta = 90°$, respectively. The white solid lines denote the geometric design rule $\beta = \eta/2$, which maximizes the skyward-routing fraction of reflected solar radiation over the full range of projected solar incidence angles. The invalid region denotes incident sunlight that cannot directly reach the facade due to geometric obstruction. **e,** Calculated angular emissivity distributions of the SRRC with different tilt angles. Tuning the tilt angle can flexibly control the angular coverage of thermal emission which approximately follows $\theta_e \geq 90° - 2\beta$. **f,** Calculated absorptivity/emissivity spectra of two multilayer-coated facets of the sawtooth structure. Both facets show low solar absorption, whereas facet 1 enables strong skyward thermal emission and facet 2 suppresses the downward thermal emission. **g,** Angular emissivity averaged over the atmospheric window (8-13 µm) of the SRRC with different tilt angles $\beta$.

The SRRC design starts with considering the constraints imposed by reciprocity and thermodynamics. For a reciprocal emitter with multiple radiative channels, breaking in-plane geometric symmetry inherently couples angularly asymmetric emission or absorption with asymmetric reflection[37] (Fig. 2a). This fundamental relationship between emission and reflection provides the physical basis for SRRC design. However, breaking geometric symmetry alone inevitably couples the angular responses across different spectral ranges, limiting the independent directional control of solar reflection and thermal emission. To overcome this limitation, we design a hybrid structure consisting of an asymmetric sawtooth grating with right-triangular cross-sectional profiles and a tilt angle $\beta$, in which the two facets of each sawtooth are coated with distinct spectrally selective multilayer films. The asymmetric geometry provides the required directional control, whereas the multilayer films independently tailor the optical responses in the solar and mid-infrared spectral ranges. This hybrid architecture enables simultaneous skyward routing of both reflected solar radiation and thermal emission (Fig. 2b).

Within this hybrid architecture, the sawtooth tilt angle serves as the key geometric degree of freedom governing the routing of reflected solar radiation. Adjusting the sawtooth tilt angle can systematically tailor the reflection paths of incident sunlight (Supplementary Note 2, Supplementary Figs. 3 and 4, and Supplementary Table 1). The geometry of the urban canyon introduces an additional design constraint, as it determines the accessible sky-view window for skyward routing of reflected solar radiation. At each position on the building facade, the local sky view angle $\eta$ determines whether incident sunlight reaches the facade and whether reflected solar radiation can escape the canyon. Specifically, sunlight can reach the building facade only when the projected solar incidence angle satisfies $\theta_i \geq 90° - \eta$, whereas reflected solar radiation can escape toward the sky only when its projected outgoing angle $\gamma$ satisfies $\gamma \geq 90° - \eta$ (Fig. 2c, left). Based on these geometric constraints, we calculate the skyward routing fraction of reflected solar radiation for an SRRC as a function of the projected solar incidence angle $\theta_i$ and sawtooth tilt angle $\beta$ under different sky-view angles (Fig. 2d). The results reveal that the optimal tilt angle satisfies $\beta = \eta/2$, providing a simple geometric design rule for maximizing the skyward routing of reflected solar radiation over the full range of projected solar incidence angles (Supplementary Note 2, Supplementary Figs. 5 and 6).

The same geometric constraint imposed by the local sky view angle also governs the routing of directional thermal emission. To maximize the net cooling power of the building facade while minimizing radiative heat exchange within the urban canyon, thermal emission of the SRRC should be confined to the accessible sky-view window (Fig. 2c, right). The hybrid structure of the SRRC also enables flexible tuning of the angular range of thermal emission by adjusting the sawtooth tilt angle (Fig. 2e), with the sky-facing facet coated with a high-emissivity film and the canyon-facing facet coated with an infrared-reflective film. Specifically, the high-emissivity angular coverage approximately follows $\theta_e \geq 90° - 2\beta$, whereas the accessible sky-view window is determined by $\theta_e \geq 90° - \eta$. Therefore, selecting $\beta = \eta/2$ aligns the high-emissivity angular range with the accessible sky-view window, enabling skyward routing of thermal emission while suppressing radiative heat exchange within urban canyons. Notably, this geometric design rule is consistent with that governing the skyward routing of reflected solar radiation, allowing a single geometric parameter to simultaneously route both reflected solar radiation and thermal emission toward the sky.

Building on this unified geometric design rule, we integrate spectrally selective multilayer films with the asymmetric sawtooth grating to decouple the optical responses in the solar and mid-infrared spectral ranges. An inversely designed $SiO_2/Al_2O_3/SiO_2/Ag$ multilayer stack is deposited on both facets of the sawtooth grating, while an additional Ag layer is coated onto the outermost surface of facet 2 (Fig. 2f, Supplementary Note 3 and Supplementary Fig. 7). In the solar spectrum, both facets exhibit high broadband reflectivity, enabling efficient skyward routing of reflected solar radiation. In the mid-infrared spectrum, facet 1 provides strong skyward thermal emission, whereas the outermost Ag layer on facet 2 suppresses downward thermal emission (Fig. 2g and Supplementary Fig. 8). Therefore, our designed SRRC achieves simultaneous skyward routing of both reflected solar radiation and thermal emission, which is essential to improving building facade cooling and reducing the MRT within dense urban canyons.

# Fabrication and characterization of the SRRC

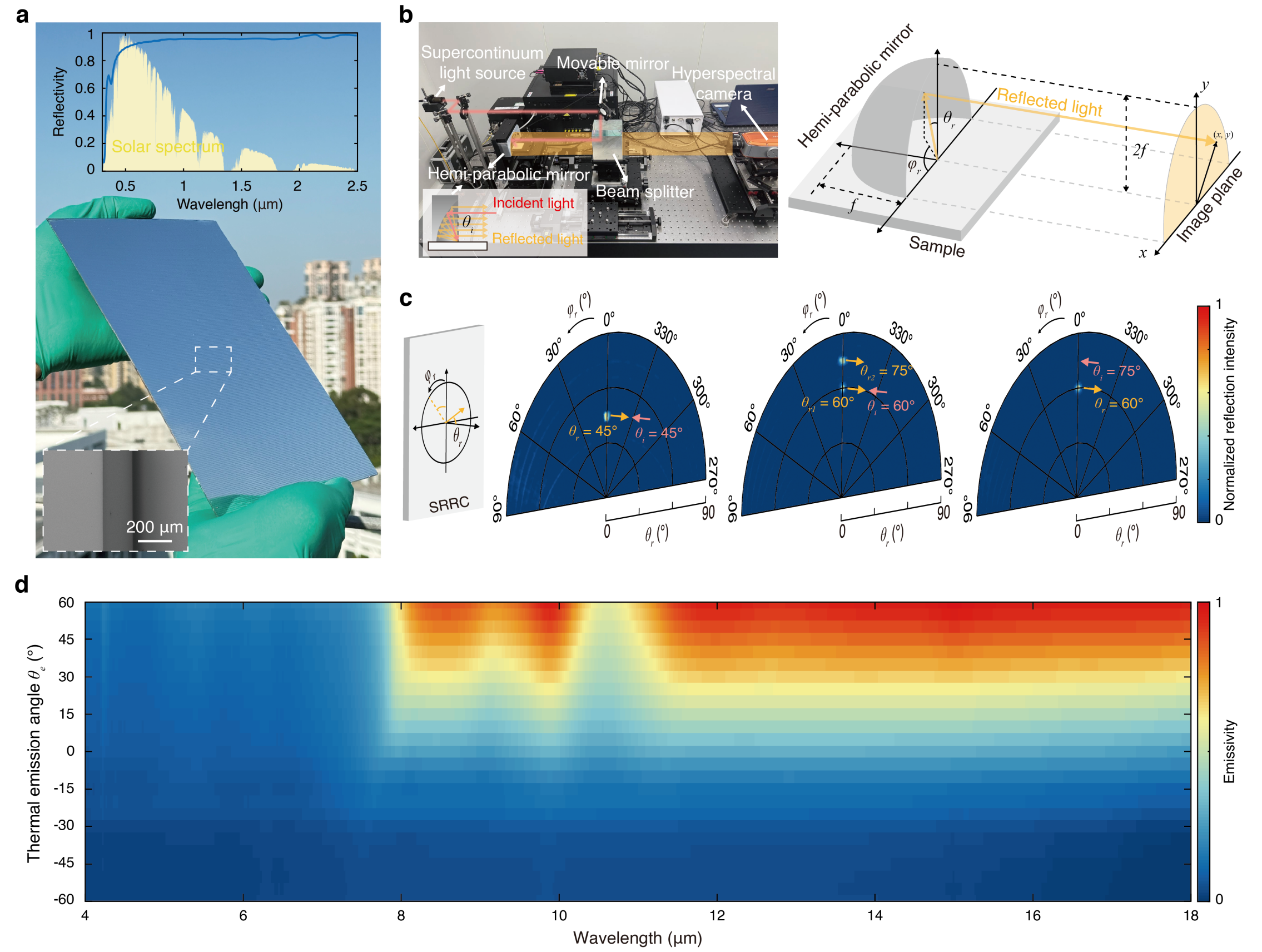

**Fig. 3. Experimental characterization of the SRRC. a**, Photograph of the SRRC with a size of 20 × 15 cm. The bottom inset shows a scanning electron microscopy (SEM) image of the SRRC, while the top inset shows its overall solar reflectivity spectrum. **b**, Photograph of the customized bidirectional reflectance distribution function (BRDF) measurement system (left) and two-dimensional mapping of the angular distribution of reflected light (right). **c**, Measured angular reflection distribution of the SRRC under incidence angles of 45°, 60° and 75°, respectively, showing pronounced skyward reflection. The red arrows indicate the incidence angles $\theta_i$, while the yellow arrows indicate the corresponding reflection angles $\theta_r$. **d**, Measured spectral angular emissivity reveals broadband angularly asymmetric thermal emission features of the SRRC.

We experimentally realize the optimized SRRC with a sawtooth tilt angle of 22.5° using a template molding technique followed by a thin-film coating process (Fig. 3a and Supplementary Fig. 9). The carefully designed multilayer film and sawtooth structure enable the SRRC to achieve broadband solar reflection, with an average solar reflectivity of 0.93 across the solar spectrum. To quantify the angular distribution of reflected light from the SRRC, we construct a customized bidirectional reflectance distribution function (BRDF) measurement system (Fig. 3b) that uses a hemi-parabolic mirror to control illumination of the sample at a prescribed incidence angle while collecting reflected light over a quarter-spherical field of view and mapping its angular distribution onto a two-dimensional image plane[38]. The hyperspectral camera then records the spatial and spectral intensity distributions on the image plane, thereby enabling direct visualization and quantitative characterization of the angular reflection distribution of the SRRC. For incidence angles of 45°, 60° and 75°, the reflected light is predominantly directed toward outgoing angles of 45°, 60° (with another component at 75°) and 60° (Fig. 3c), respectively. These measured reflection distributions are consistent with the theoretical analysis and geometric design rule, confirming the skyward-routing behavior of the SRRC. In contrast, the diffuse radiative cooler distributes reflected sunlight relatively uniformly over a broad angular range (Supplementary Fig. 10). Together with the high broadband solar reflectivity of the SRRC, this directional reflection minimizes solar absorption by the facade while reducing solar trapping and shortwave radiative loading within the urban canyon. We further characterize the directional thermal emission of the SRRC using a customized angle-resolved thermal emission spectrum measurement system[17]. The measured spectra reveal pronounced angularly asymmetric thermal emission, with high emissivity confined primarily to sky-facing directions and suppressed emissivity toward canyon-facing directions (Fig. 3d). These measurements experimentally demonstrate the skyward-routing capability of the SRRC, which selectively redirects both reflected solar radiation and emitted thermal radiation toward the sky.

# Outdoor demonstration of urban heat mitigation

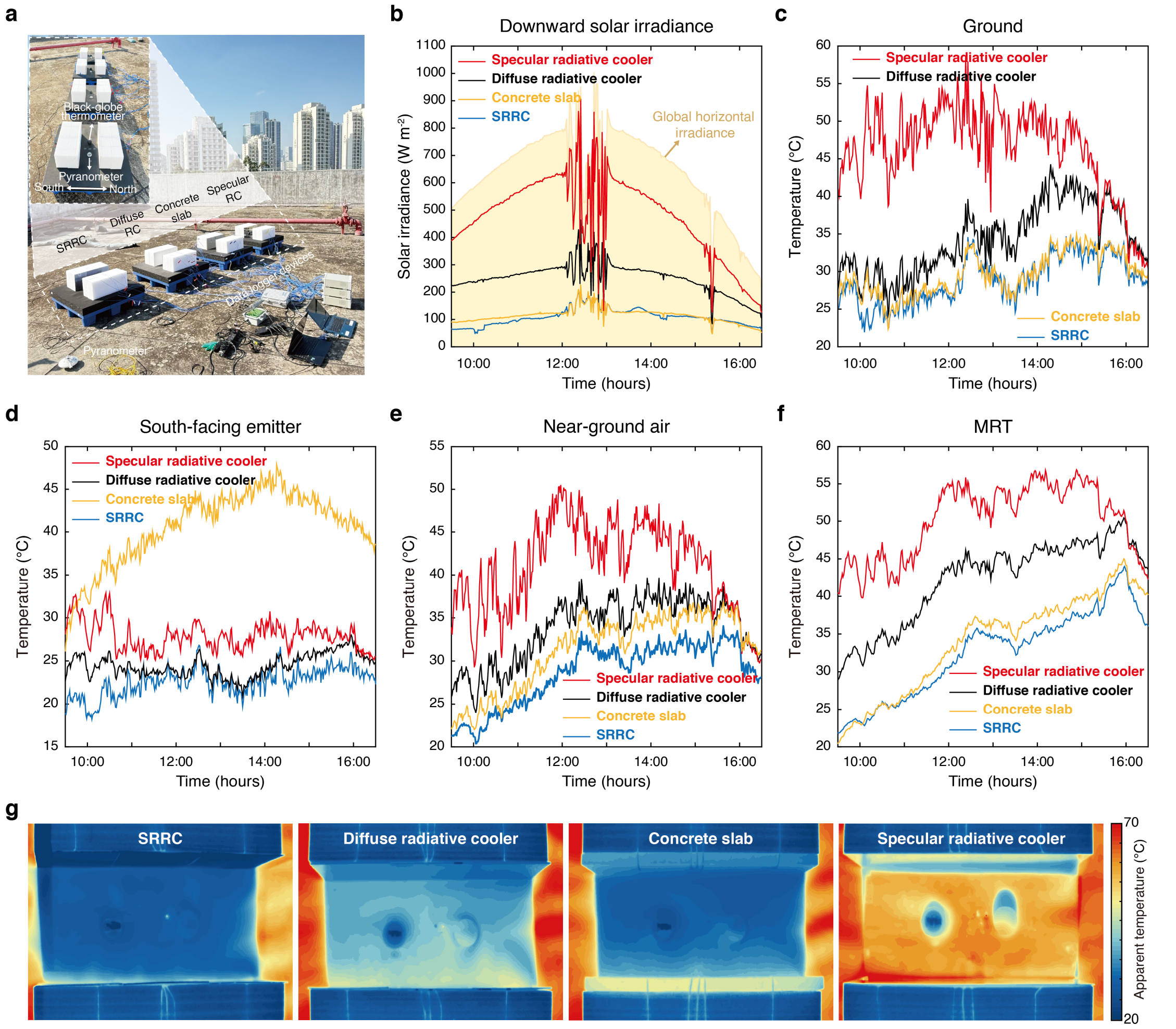

**Fig. 4.** Outdoor demonstration of urban heat mitigation in a model urban canyon**.** **a**, Photograph of outdoor measurement setups. The SRRC, diffuse radiative cooler, specular radiative cooler and concrete slab are each used as building facade materials in individual scaled canyon models. The inset shows the pyranometer and black-globe thermometer positioned at the center of each canyon to measure the solar irradiance received in the canyon and estimate the MRT, respectively. **b-f**, Measured daytime downward solar irradiance (b), ground temperature (c), south-facing facade temperature (d), near-ground air temperature (e) and the MRT (f) of each scaled canyon model. The yellow shaded region in (b) indicates the measured global horizontal irradiance. The canyon equipped with the SRRC exhibits the lowest solar irradiance, ground temperature, south-facing facade temperature, near-ground air temperature and MRT among all canyon models. **g**, Thermographic images of the different setups under peak solar irradiance (about 800 W $m^{-2}$), showing reduced heat accumulation within the urban canyon for the SRRC compared with the control setups.

To evaluate the effectiveness of the SRRC in mitigating heat within urban canyons, we conduct outdoor measurements on clear days in Shenzhen, China (Supplementary Fig. 11). For comparison, a specular radiative cooler, a diffuse radiative cooler, and a bare concrete slab representing a conventional building material are used as control groups (Supplementary Figs. 12 and 13). All control groups exhibit omnidirectional thermal emission features. We vertically mount all samples within scaled canyon models with the canyon axis oriented along the east–west direction (Fig. 4a). A pyranometer, a black-globe thermometer and a wind temperature sensor are positioned in each canyon model to measure the solar irradiance received in the canyon, estimate the MRT and monitor the near-ground air temperature, respectively.

During the daytime measurements, the SRRC provides the best overall canyon thermal management performance among all canyon models. It leads to the lowest downward solar irradiance, ground temperature, south-facing facade temperature, near-ground air temperature and MRT, owing to its capability to simultaneously route both reflected solar radiation and thermal emission toward the sky. Specifically, the canyon equipped with the SRRC receives an average daytime solar irradiance of 108 W $m^{-2}$, compared with 251 W $m^{-2}$ for the diffuse radiative cooler, 483 W $m^{-2}$ for the specular radiative cooler, and 114 W $m^{-2}$ for the concrete slab (Fig. 4b). This substantial reduction in the solar irradiance received in the canyon suppresses street-level heating. As a result, the SRRC reduces the average daytime ground temperature by 5.5 °C, 17.5 °C and 0.8 °C relative to the diffuse radiative cooler, specular radiative cooler and concrete slab, respectively, with maximum reductions of 10.7 °C, 29.7 °C and 5.9 °C, respectively (Fig. 4c). The average ground temperature in the concrete-slab case is comparable to that of the SRRC case because the concrete slab absorbs, rather than reflects, much of the incident sunlight, thereby reducing reflected solar radiation reaching the canyon ground. However, this apparent benefit comes at the cost of substantial facade heating. In contrast, the SRRC simultaneously maintains strong skyward solar reflection and skyward thermal emission. This coordinated control suppresses sunlight trapping within the canyon, while enabling efficient radiative heat dissipation toward the cold sky and reducing longwave radiative heat exchange with the canyon. As a result, the SRRC reduces the average daytime south-facing facade temperature by 1.9 °C, 5.3 °C and 18.1 °C relative to the diffuse radiative cooler, specular radiative cooler and concrete slab, with maximum reductions of 5.9 °C, 11.8 °C and 24.8 °C, respectively (Fig. 4d). Moreover, by reducing both ground heating and downward longwave radiative heat exchange between building facades and the street level, the SRRC lowers the average near-ground air temperature by 5.2 °C, 12.5 °C and 2.7 °C relative to the diffuse radiative cooler, specular radiative cooler and concrete slab, with maximum reductions of 8.4 °C, 21.8 °C and 4.7 °C, respectively (Fig. 4e).

More importantly, the SRRC reduces not only the temperatures of individual canyon components but also the MRT. This reduced radiative exposure results in the lowest MRT among all canyon models (Fig. 4f). Specifically, the SRRC reduces the daytime average MRT by 9.7 °C compared with the diffuse radiative cooler and by 17.7 °C compared with the specular radiative cooler, with peak reductions of 13.5 °C and 24.6 °C, respectively. It also outperforms the concrete slab, reducing the average MRT by 1.5 °C, with a peak reduction of 4.2 °C. Thermographic images acquired under peak solar irradiance further show that the SRRC reduces heat accumulation within the urban canyon, supporting its effectiveness for urban heat mitigation (Fig. 4g).

Our experimental results further reveal the critical limitation of conventional facade radiative cooling: cooling an individual facade does not necessarily mitigate heat across the urban canyon. Conventional radiative coolers reduce solar absorption by the facade, but their diffuse or specular reflection increases shortwave radiative loading within the canyon, while their omnidirectional thermal emission facilitates longwave radiative exchange with hot canyon surfaces. Concrete presents the opposite limitation: its low solar reflectance limits reflected sunlight within the canyon but causes substantial facade heating through solar absorption. By coordinating the skyward routing of reflected sunlight and thermal emission, the SRRC addresses this fundamental challenge, simultaneously lowering facade and ground temperatures and reducing pedestrian-level MRT.

# Urban heat mitigation potential

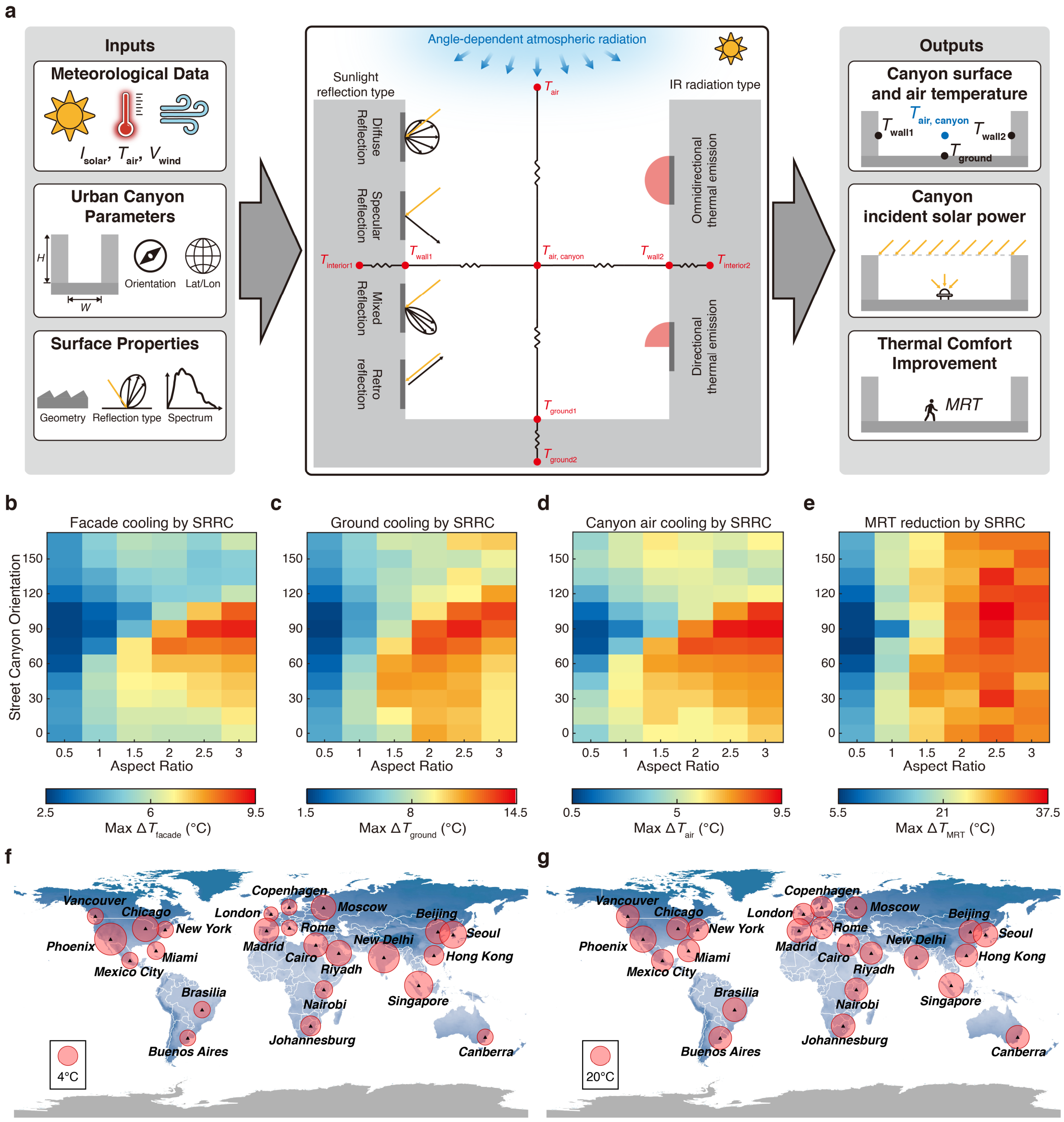

**Fig. 5. Urban heat mitigation potential of the SRRC across diverse urban morphologies and global climates.** **a**, Schematic of the high-fidelity ray-tracing-coupled urban canopy model (RT-UCM). This framework integrates spectral and directional ray-tracing algorithms with a transient energy-balance scheme to resolve the coupled radiative, convective, and conductive heat transfer within urban canyons. **b-e**, Maximum daytime reductions in building facade temperature (b), ground temperature (c), canyon air temperature (d), and MRT (e) achieved by the SRRC relative to a conventional diffuse radiative cooler under typical clear summer conditions in Beijing. **f,g**, Global analysis showing the maximum daytime reductions in building facade temperature (f) and MRT (g) achieved by the SRRC relative to the diffuse radiative cooler across diverse geographic locations and climatic conditions, where the circle size represents the magnitude of the temperature reduction.

To evaluate the urban heat mitigation potential of the SRRC in realistic urban environments, an urban canopy model that captures the coupled radiative, convective, and conductive processes governing canyon microclimates is essential[39]. Conventional urban canopy models (UCMs) typically assume building facades to be geometrically planar and optically Lambertian surfaces[40–43]. They calculate radiative exchange using simplified view factors with single albedo or emissivity values and parameterize atmospheric longwave radiation via an angle-independent effective sky temperature. However, these simplifications cannot capture the complex multiple reflection paths in urban canyons or the non-Lambertian radiative behavior of structured surfaces with directional reflection and thermal emission. Consequently, conventional models may underestimate both the cooling capacity of the entire urban canyon and the radiative loads on building facades and pedestrians.

To overcome these limitations, we develop an RT-UCM that couples spectral and directional ray tracing with a transient surface energy-balance model (Fig. 5a, Supplementary Note 4 and Supplementary Figs. 14-18). By coupling conduction, convection, and explicit solar and thermal radiation transfer within a unified framework, the RT-UCM enables an angularly resolved assessment of the thermal management performance of the SRRC at the urban-canyon scale.

Using this RT-UCM framework, we systematically investigate the thermal management potential of the SRRC across a broad geometric parameter space, including different canyon aspect ratios ($h/w$) and street orientations under typical clear summer conditions in Beijing (Supplementary Fig. 19). Compared with the baseline scenario using ideal diffuse radiative coolers, the SRRC consistently shows stronger thermal management performance across all evaluated metrics (Fig. 5b-e). Notably, its cooling advantage becomes more pronounced at higher aspect ratios. In deep urban canyons, conventional diffuse radiative coolers exacerbate multiple solar reflections and radiative trapping. In contrast, the SRRC effectively "optically widens" the canyon by routing reflected sunlight skyward, thereby decoupling the ground from facade-reflected solar loads. Consequently, the SRRC achieves maximum daytime temperature reductions of up to 9.1 °C for the building facade (Fig. 5b) and 13.8 °C for the ground (Fig. 5c). The resulting reduction in heat accumulation within the canyon lowers the air temperature by up to 9.3 °C (Fig. 5d). Furthermore, by reducing both multiple solar reflections and downward longwave emission, the SRRC substantially alleviates pedestrian radiative exposure, delivering a maximum MRT reduction of 37.3 °C (Fig. 5e). The detailed evolution of these thermal metrics under various street orientations for a representative canyon ($h/w = 1.5$) further demonstrates the persistent daytime thermal management performance of the SRRC (Supplementary Figs. 20-23). Moreover, compared with specular radiative coolers and conventional building material, the SRRC consistently achieves substantial average and peak daytime reductions across all evaluated metrics (Supplementary Figs. 24–26).

To assess its broader climatic applicability, we extend the analysis to diverse geographic locations and climatic conditions. The global maps of maximum daytime reductions in building facade temperature and MRT show that the SRRC broadly reduces urban heat loads across a wide range of latitudes compared with conventional diffuse radiative coolers (Fig. 5f, g and Supplementary Fig. 27). Specifically, it achieves peak reductions of up to 10.5 °C in building facade temperature (Fig. 5f) and 37.5 °C in MRT (Fig. 5g) in regions with intense solar irradiance. Similar cooling trends are observed for ground and air temperatures, while comparisons with specular coolers and conventional building materials further confirm the robust performance of the SRRC (Supplementary Figs. 28 and 29). These results show that the benefits of skyward routing persist across diverse climatic conditions, supporting its broader application for passive facade thermal management and urban heat mitigation from tropical to temperate regions.

## Discussion

We develop an SRRC that addresses a fundamental challenge in radiative cooling for urban heat mitigation through coordinated directional control of solar reflection and thermal emission. By routing both solar and thermal radiation toward the sky, the SRRC reduces heat loading within the canyon, thereby lowering facade and ground temperatures as well as pedestrian-level MRT. The sawtooth structure provides a unified geometric degree of freedom for matching the angular ranges of solar reflection and thermal emission to the accessible sky-view window, enabling robust performance across diverse canyon morphologies and climates. Beyond vertical facades, this skyward-routing strategy could apply to building-envelope components with diverse orientations, geometries, and functions, including windows and adaptive building envelopes. Moreover, our work motivates a broader rethinking of radiative-cooler design, shifting the focus from increasing the solar reflectivity and infrared emissivity of isolated surfaces to controlling the direction and spatial distribution of radiative energy flows across the surrounding environment. The ability to deliberately route radiation toward desired directions and locations according to application-specific needs could extend our strategy to solar-energy harvesting, thermal management, and other technologies. More broadly, this design perspective could stimulate advances in functional materials, photonic design, and scalable fabrication, opening new avenues for directional and spatial control of radiation and expanding its potential applications in sustainable energy technologies and climate-resilient urban development.

## Data availability

The data supporting the findings of this study and the Supplementary Information are available from the corresponding authors upon reasonable request.

## Acknowledgements

The authors thank Haiwei Yin, Ke Han, and Yuancheng Qian from Ideaoptics Inc. for offering test instruments. The authors thank Yanlei Liu, Longfei Li and Yufang Liu from Henan Normal University for their technical support in setting up the BRDF measurement system.

## Funding

National Natural Science Foundation of China (grant nos. T2525033, 62134009, 62121005, 62605407), the International Partnership Program of Chinese Academy of Sciences for Future Network (Grant No. 171GJHZ2023038FN), Jilin Provincial Scientific and Technological Development Program (Grant No. SKL202401020, 20260602018RC) and Postdoctoral Fellowship Program and China Postdoctoral Science Foundation (Grant No. BX20250359). Prof. Wei Li acknowledges the support from the New Cornerstone Science Foundation through the XPLORER PRIZE.

## Author contributions

W.L. conceived the project. W.M., F.X., H.P., W.L., and F.W. performed the theoretical calculations and design. W.M., F.X., T.M., S.A., M.G., J.W., Y.A., K.S., C.Q., and Y.S. performed the measurements. W.M., F.X., and T.M. prepared the samples. W.L., W.M., and F.X. discussed and analyzed the results. W.L., W.M., F.X., and F.W. wrote and revised the manuscript with input from all authors. W.L. supervised the project.

## Competing interests

The authors declare no competing interests.